# Metadata and Discovery Features in Ten Institutional Repositories: A Comparison of Selected Chinese and U.S. Cases

Ziyang Xu

School of Library and Information Studies, University of Oklahoma,

Norman, Oklahoma, USA

## Abstract

**Purpose**
This study examines differences in metadata, faceted navigation, and search and discovery features across ten purposively selected, publicly accessible institutional repositories (IRs) in China and the United States, and considers how these interface patterns relate to their institutional and scholarly contexts.

**Design/methodology/approach**
A comparative website audit and structured content analysis were conducted on five Chinese and five U.S. IRs. Public interfaces were assessed across four dimensions: metadata display, faceted navigation, search and result functions, and item-level discovery and access. Metadata fields with equivalent meanings were mapped to a common vocabulary and coded according to their visible presence.

**Findings**
The selected U.S. repositories generally emphasised standardised bibliographic metadata, simpler navigation, broader inclusion of grey literature, and more visible direct full-text access. Several selected Chinese repositories showed stronger integration with Current Research Information Systems (CRIS), including research-evaluation indicators, more complex facet structures, advanced search functions, and scholar profiles, while some relied on external commercial databases for full-text access. These patterns are consistent with differences in platform implementation, institutional priorities, research-evaluation practices, copyright environments, and policy settings.

**Research limitations/implications**
The purposive sample is limited to ten publicly accessible repositories, and the analysis focuses on visible interface features rather than API-level metadata or large-scale quantitative data.

**Originality/value**
The study integrates metadata, navigation, search, discovery, and access within a single cross-context repository audit and highlights the growing convergence between institutional repositories and CRIS-oriented research information functions.

## Introduction

In the past thirty years, the paradigm of global academic communication has experienced a historical shift from “closed publication” to “Open Science”, with the first web-based preprint server, arXiv, established in 1991. However, because of rising subscription costs for scholarly journals , Open Access (OA) has been developed to break down the information barriers and achieve freedom of research outcomes. As a new form of scholarly publishing, OA aims to make academic information freely available to the entire scholarly community. The Budapest Open Access Initiative (2002) defines OA as:

> *By “open access” to this literature, we mean its free availability on the public internet, permitting any users to read, download, copy, distribute, print, search, or link to the full texts of these articles, crawl them for indexing, pass them as data to software, or use them for any other lawful purpose, without financial, legal, or technical barriers other than those inseparable from gaining access to the internet itself.*

OA mainly operates through two models: the Gold model and the Green model. Green OA refers to the practice of self-archiving scholarly works, in which authors deposit their publications on personal websites or in institutional repositories (IRs). As the fundamental infrastructure supporting Green OA, Lynch (2003) broadly defined an Institutional Repository (IR) as a highly structured collection of digital materials produced by scholars affiliated with a university or research institution. The pioneers of academic repository projects, the Eprints project at Southampton (founded in 2001) and the DSpace initiative at MIT (2002), catalyzed a surge in the development of IRs across higher education institutions. IRs preserve and disseminate the research work and function as a window for universities to showcase their academic contributions and promote the democratization of knowledge.

An IR can be considered a core strategic asset of university knowledge management that goes beyond the pure digital archive. In the current academic evaluation system, the role of IR is becoming prominent. For the academic institution, IRs can increase downloads and citation frequency by enhancing the visibility and prestige of research outcomes (Jain, 2011). In addition, altmetrics and webometrics have become important complementary approaches for evaluating research visibility and institutional impact (Aguillo, 2020). Altmetrics capture the online attention received by research outputs, whereas webometrics assess the web presence and visibility of institutions and their scholarly resources. IRs are closely related to these indicators because they provide open access to research outputs. For universities seeking greater academic visibility and impact, a well-established IR reflects a university’s scholarly capacity while offering a measurable indicator for evaluating research productivity and social impact.

According to the statistics from the Registry of Open Access Repositories (ROAR), there has been a sharp rise in the number of IRs, especially since 2012. As of May 2026, the total number has reached 5,895, with the United States accounting for the highest proportion—882 repositories (15%). Because of its profound academic foundation and mature policy environment, the United States, one of the initiators of the OA movement, has held a leading position.

While the United States provides a useful comparison because of its early repository development and established public-access policy infrastructure, it remains unclear whether such a model is universally applicable across different national contexts. In particular, countries with distinct scholarly communication infrastructures may exhibit alternative patterns of repository development. China, as another major producer of scientific research, has developed its IRs within a distinct academic, technological, and administrative context. A comparison of selected repositories in the United States and China provides a useful lens for exploring how observed interface patterns may relate to different institutional and national contexts.

This study examines IRs from a user-facing repository interface perspective, focusing on metadata coverage, navigation design, and search and discovery capabilities. The purpose of this study is not to determine whether Chinese or American academic institutional repositories are more advantageous, but rather to investigate a question: what differences exist between institutional repositories in Chinese and U.S. universities.

# Related Work

The development of IRs is uneven globally. Developed nations, such as the United States and Germany, started early and have achieved mature development, while developing countries have seen rapid increases in recent years, but a gap still remains (Pinfield et al., 2014). The development of IRs in U.S. universities began relatively early. Early census data revealed that approximately 50% of colleges or universities had implemented, were planning, or were piloting IRs by 2007 (Markey et al., 2007).

At the policy and institutional level, The 2024 NIH Public Access Policy, effective July 1, 2025, requires NIH-supported author accepted manuscripts to be submitted to PubMed Central upon acceptance and made publicly available without embargo upon the official date of publication (National Institutes of Health, 2025), and the 2022 White House Office of Science and Technology Policy (OSTP) memo recommended that federal agencies update their public access policies no later than December 31, 2025, to make federally funded research outputs publicly accessible without embargo (Office of Science and Technology Policy, 2022).

At the individual university level, faculty-approved deposit mandates at institutions like Harvard, MIT, and the University of California system grant the institution certain non-exclusive rights over the scholarly articles their faculty publish in the future (Kim and Oh, 2021). Second, in terms of IP infrastructure, research by Pinfield et al. (2014) shows that DSpace, originally developed by MIT and HP, has the highest global adoption rate, accounting for approximately 41% of IR usage. In addition, U.S. IRs also frequently use Bepress and Fedora. (Rieh et al., 2007). This has provided U.S. institutions with a significant advantage in building and managing IRs. However, due to restrictions on Google functionality in mainland China, IRs designed with the DSpace architecture require modification and upgrading (Yang et al., 2018). To solve this problem, the Computer Network Information Center (CNIC) of the Chinese Academy of Sciences (CAS) launched a large-scale localization project. They stripped down the DSpace software package and rebuilt it into CSpace, a highly customized, natively Chinese platform (Zhu et al., 2013).

The origin of the OA movement in China can be traced back to the signing of the Berlin Declaration by the President of the CAS, and the first academic institutional repository in mainland China was established by Xiamen University in 2005 (Sheikh and Richardson, 2026). As of 2021, China had developed 48 registered repositories, ranking 12th globally, according to a study on Chinese OA databases by Li et al. (2022). In China, the development of IRs has been largely driven by governmental support (Cho, 2019).

The CAS launched the China Open Access Journals (COAJ) and established the CAS IR Grid in 2009 as a collective repository to ensure access and preservation of its research outputs (Zhu et al., 2010). Similarly, the China Academic Library & Information System (CALIS) initiated its institutional repository project in 2011. Since 2015, CAS has required its affiliated research institutes to provide OA versions of their publications within twelve months of release (Van Noorden, 2014).

Although China is comparable to other countries in the sheer number of its OA policies, it lags behind in the development and implementation of these policies (Chen et al., 2025). There is a general consensus among studies of Chinese IRs that their development is still in its infancy, lagging behind Western countries (Zhao et al., 2012). Recent studies show that China ranks second globally in its share of scientific publications, following only the U.S. (Pisani et al., 2025). Nevertheless, China remains significantly behind in the construction and development of IRs. Recent studies primarily attribute this to the following factors:

First, the limited intellectual property (IP) awareness among the Chinese public raises concerns among scholars about their work being misused or plagiarized, leading to their reluctance to participate in OA (Fang and Zhu, 2006). In a globalized academic environment, scholars from non-English-speaking countries often face significant pressure to publish in English, which further discourages them from contributing to IRs in their native languages (Fung, 2008; Loria and Arroyo, 2005; Xia, 2012). Furthermore, unlike the North American academic publishing model, which is sustained by expensive institutional subscriptions, China’s journal system is not maintained by a commercial subscription market and thus lacks the so-called ’serials crisis’ (Montgomery and Ren, 2018). This absence consequently reduces the compelling incentive for OA development. China has invested in institutional repository development, but these archives primarily contain older literature rather than the most recently published research output (Zhong and Jiang, 2016). This suggests that Open Access in China is characterized more by open archiving than by open dissemination.

## Methodology

This study used a comparative website audit and structured content analysis to examine the public interfaces of ten institutional repository cases in China and the United States. The analysis focuses on four dimensions: metadata display, faceted navigation, search and result functions, and item-level discovery and access functions. Metadata coverage is assessed by recording the presence or absence of selected fields on item pages. Platform-specific labels with equivalent meanings were mapped to a common field vocabulary. For example, *Creator* and *Author* were coded as Author; Faceted navigation is assessed by identifying the available browsing and filtering categories on each repository interface. To evaluate the search and discovery functions of the institutional repositories, the author simulated an information retrieval task to examine whether the search forms support advanced features, such as field selection and Boolean operators. Additionally, individual item pages were reviewed to check for repository-generated recommendations, hosted full texts, and author aggregation capabilities.

## Sampling

This study employs purposive sampling to select ten publicly accessible repository cases from research-intensive universities in China and the United States. In selecting the Chinese sample, most IRs at Chinese universities are restricted, only allowing access to on-campus users. Therefore, this study selected five institutions whose IRs are publicly accessible and directly available to the general public: Chongqing University, Southern University of Science and Technology, Shanghai Jiao Tong University, Wuhan University, and Fuzhou University. Regarding the selection of U.S. university IR samples, this study primarily focused on flagship state universities because their funding sources and administrative structures are more analogous to those of universities in mainland China. Additionally, to include variation in repository software platforms among the selected U.S. cases, the selection of institutions also considered the variation in institutional repository software platforms, ultimately selecting the University of California, Berkeley, University of Michigan, Ann Arbor, University of Texas at Austin, University of Nebraska–Lincoln, and the University of North Carolina at Chapel Hill. Data was collected between March 2026 and Aug 2026. For each repository, the homepage, browser interface, faceted navigation panel, and public item records were examined. Metadata fields were coded as present when they appeared visibly on the public item page or public metadata display.

Table I presents the repository platforms and content scope of ten sample universities in China and the United States. Within the selected cases, the five Chinese repositories covered a narrower range of content types than the five U.S. repositories. The selected Chinese cases concentrated mainly on published outputs, whereas the selected U.S. cases included a wider range of grey-literature categories.

Moreover, the five selected U.S. cases included a broader range of repository, data-hosting, and publishing functions. For example, the UC Berkeley’s eScholarship and the University of Nebraska–Lincoln’s Digital Commons not only serve as repositories for scholarly works but also perform publishing functions. The University of Michigan has expanded its IR, which is called Deep Blue, to not only include the normal textual output, like journal articles, dissertations, and theses but now has expanded to include the ability to include the research data that researchers have accumulated throughout their studies.

Table I. Institutional Repository Platforms and Content Scope

| **Institution** | **Website** | **Software** | **Scope** |
| --- | --- | --- | --- |

| Institution | Website | Software | Scope |
| --- | --- | --- | --- |
| **China** | | | |
| Chongqing University | https://ir.cqu.edu.cn/display/index | VIP Smart Lib | Journal Paper, Patent, Conference Paper, Project, Book, Book Chapter |
| Southern University of Science and Technology | https://kc.sustech.edu.cn/ | CSpace | Journal Paper, Patent, Conference Paper, ETDs, Book, Book Chapter |
| Shanghai Jiao Tong University | http://www.ir.lib.sjtu.edu.cn/home | CSpace | Journal Article, ETDs, Conference Paper, Patents, Funding, Book |
| Wuhan University | https://openir.whu.edu.cn/Home\#page2 | Not available | Journal Article, Conference Paper, ETDs, Book, Book Chapter, Patent, Standard |
| Fuzhou University | http://irp.fzu.edu.cn/index | Beijing Aegean Software | Journal Article, Conference Paper, Patents |
| **United States** | | | |
| UC Berkeley | https://escholarship.org/ | California Digital Library | Postprint, Working paper, Dissertations, Student capstone projects, Seminar / conference proceedings |
| University of Michigan, Ann Arbor | https://www.lib.umich.edu/collections/deep-blue-repositories | Fedora / DSpace | Journal Article, Conference Paper, Dissertation, Report & Working Paper, Datasets |
| UT Austin | https://repositories.lib.utexas.edu/ | DSpace | ETDs, Faculty/Researcher Works, Student Works, Conference Proceedings and Journals, UT Communities |
| University of Nebraska-Lincoln | https://digitalcommons.unl.edu/ | Digital Commons | Journal Articles,ETDs,Manuscripts,Preprints,Conference Paper, Reports,Book Chapter,Creative Work,University Publication |
| UNC Chapel Hill | https://cdr.lib.unc.edu/ | Fedora | Publication, Books & Chapter, Datasets, Research Material, ETDs, Learning Material, Journals, conference proceedings and newsletters sponsored by UNC |

## Findings

### Public-facing Metadata Analysis

The construction of metadata for current IRs is broadly based on Dublin Core. The OAI-PMH protocol requires repositories to disseminate unqualified Dublin Core metadata through the reserved oai_dc metadataPrefix, while allowing additional XML-based metadata formats (Lagoze et al., 2002). As a result, all OAI-PMH-compliant repositories are required to expose metadata in a simple Dublin format. In addition, an emerging trend observed in the surveyed repositories is the integration of IRs with Current Research Information Systems (CRIS), resulting in the introduction of metadata that extends beyond traditional bibliographic description. Traditional metadata classification methods are primarily system-oriented, such as descriptive, structural, and administrative and markup metadata (Riley, 2017). These metadata are often referred to as "second-class citizens," existing merely for computers to correctly access and store data, rather than being treated as independent knowledge resources or decision-support tools (Jeffery, 2000; Sen, 2004). Therefore, from a user experience perspective, this classification system cannot explain how metadata supports user information discovery behavior in IRs.

Jeffery et al. (2002) proposed a three-part schema—comprising schema, navigational, and associative elements—which falls under "research semantic metadata classification in the CRIS context" and partially overlaps with the research semantics found in IRs. Therefore, building upon Jeffery’s research semantic framework, this study further addresses the level of institutional repository fields by classifying IR metadata into four primary categories: core bibliographic fields, descriptive and classification fields, research evaluation and usage indicators, and Persistent Identifiers (PIDs) and Links. This classification aims to more accurately reflect the semantic roles and application scenarios of IR fields within the academic ecosystem.

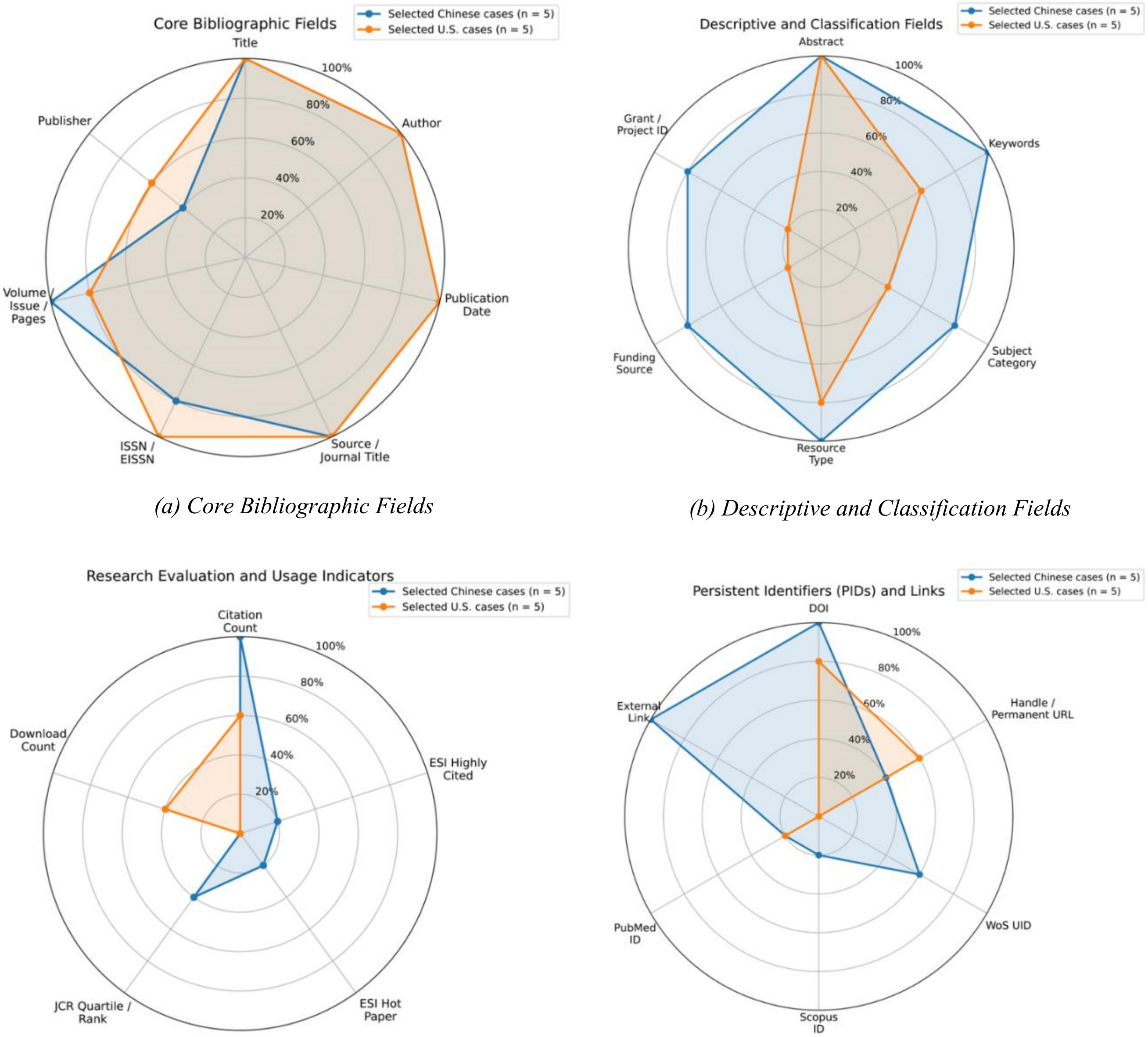

*(a) Core Bibliographic Fields*

*(b) Descriptive and Classification Fields*

*(c) Research Evaluation and Usage Indicators*

*(d) Persistent Identifiers (PIDs) and Lin*

*Figure 1. Public-facing Metadata Fields Observed across the Ten Selected Repository Cases*

As shown in Figure 1, core bibliographic display was broadly comparable across the two country groups. Title, author, publication date, and source or journal title were visible in all ten cases. The DSpace systems, led by Umich and UT Austin, feature a full item page for each record, which details the 15 standard Dublin Core metadata elements, such as dc.identifier.issn. The metadata management in these IRs is highly standardized, strictly adhering to the Dublin Core protocol, but their readability for end-users is generally low.

However, the IRs of Chinese universities examined in this study exhibit a far greater level of detail concerning research evaluation and metrics than their U.S. counterparts, and feature distinctive fields such as ESI Highly Cited Paper, ESI Hot Paper, and JCR Quartile. None of the five selected U.S. templates displayed ESI or JCR fields, while citation or download indicators appeared in some cases. Another notable difference is observed in Persistent Identifiers (PIDs) and External Links, where while repository handles or permanent URLs appeared in two. WoS accession numbers appeared in three cases. Furthermore, what is not listed in the table above is the Creative Commons license for each repository entry. Visible licence information appeared more frequently in the selected U.S. cases than in the selected Chinese cases.

## Faceted Navigation

As shown in Table II, the ten repositories contained 112 raw facet occurrences before semantic normalisation. Ranganathan (1960) introduced the concept of analyzing and organizing complex subjects through facet decomposition in the 1930s. He described five fundamental facets, which he called PMEST in his Colon Classification scheme: Personality, Matter, Energy, Space, Time. As seen in the corresponding table, the facets observed in the selected U.S. cases can be interpreted as broadly corresponding to several PMEST dimensions, focusing more on the inherent time and space dimensions of the resource itself. As with the metadata fields discussed above, Chinese facet structures incorporate numerous metrics from the academic evaluation system.

Secondly, sampled Chinese IRs exhibit a complex classification hierarchy in their faceted classification, with the systems at SUSTech and SJTU, for example, featuring 18 and 21 distinct facet fields, respectively. Moreover, there is semantic overlap in the logic of facets, such as between ESI subject and WOS subject, or between First Affiliation and First Author Affiliation.

Table II. Comparison of Facet Fields in IRs of Chinese and U.S. Universities

| Country | Institution | Facet Fields |
| --- | --- | --- |
| China | Chongqing University | Review Status; Output Type; Project Type; Publication Type; Document Type; Year; Subject; Language; Discipline; Indexing Databases; Author(s); Institution; Co-authors; Collaborating Institutions |
| China | Southern University of Science and Technology | Departments; Publication Year; Document Type; Indexed By; SUSTech Authorship; Important Publications; Authors; ESI Research Field; Source Title; Language; Fulltext; Data Source; Open Access; Graduate Achievements; Funding Organization; Funding Project; Graduate Cultivating Mode; International collaborative paper |
| China | Shanghai Jiao Tong University | Data Type; ESI Subject; Major Achievement; Year; Author; WOS Subject; Degree Name; Source Publication; Date Issued; Edition; Original Literature Type; First Affiliation; First Author Affiliation; Corresponding Affiliation; Departments; Data Sources; Cooperative Institutions; Cooperation Country; Fulltext; ESI Highly Cited Release Dates; ESI Hot Release Dates |
| China | Wuhan University | Output Type; Database; Year; Open Access; Journal Article Publication Status; Language; Article Reprint; Patent Type; Accepting Authority; Patent Validity; Degree Thesis Type; Internal Unit; Source Publication; Source Journal Quartile (JCR); Source Journal Quartile (CAS); Historical Data |
| China | Fuzhou University | Year; Document Type; Indexed Databases; College; Discipline & Journal Ranking; Language |
| U.S. | UC Berkeley | Peer Review; Supplemental Material; Publication Year; Campus; Department; Journal; Discipline; Reuse License |
| U.S. | University of Michigan, Ann Arbor | Author; Peer Reviewed; Type; Source Publication; Primary Subject; Secondary Subject; Date Published; Has Files |
| U.S. | University of Texas at Austin | Author; Subject; Date; Department; Has Files |
| U.S. | University of Nebraska–Lincoln | Discipline; Keyword; Publication Year; Publication; Publication Type; File Type |
| U.S. | University of North Carolina at Chapel Hill | Resource Type; Creator; Departments; Date; Keyword; Subject; Advisor; Version; Language; Collection |

## Search and discovery capabilities

Table III shows that all five Chinese IRs support advanced search functions, including multi-field queries, Boolean logic, and complex filtering, which resemble the search logic used in databases. Furthermore, all five institutions support a "search within results" function. Multi-field advanced-search functions were observed in three of the five selected U.S. cases: UT Austin, the University of Nebraska–Lincoln, and UNC Chapel Hill.

On their search results pages, three selected Chinese interfaces provided sorting based on citation counts or journal impact indicators, such as WoS citation counts, which were entirely absent from the five US universities. The U.S. interfaces mainly sorted records by relevance, title, author, publication date, or deposit date.

Table IV examines the information discovery and access functions of the individual item result page. The IRs at SJTU, WHU, and FZU provide recommended related documents when users open a specific record. Among the five universities surveyed in the U.S., only the UC Berkeley’s eScholarship system provides a similar feature. In addition, a distinctive feature of Chinese IRs examined in this study is the establishment of specialized scholar databases, such as scholar profiles or personal academic pages, whereas among the five selected U.S. cases, author access was generally limited to browsing, clickable author names, or basic aggregation. Finally, in several selected Chinese cases, item pages linked to external databases rather than providing a locally hosted full text.

Table III. Search Formulation, Result Refinement, and Sorting Functions

| Institution | Field Selector | Multi-field Query | Boolean Operators | Exact-match Control | Search within Results | Faceted Filtering | Observed Sorting Options |
|---|---|---|---|---|---|---|---|
| **China** | | | | | | | |
| Chongqing University | ✓ | ✓ | ✓ | ✓ | ✓ | ✓ | Publication date |
| Southern University of Science and Technology | ✓ | ✓ | ✓ | ✓ | ✓ | ✓ | Publication date; title; submission date; WoS cited count; author; journal impact factor |
| Shanghai Jiao Tong University | ✓ | ✓ | ✓ | ✓ | ✓ | ✓ | Relevance; publication date; submission date; WoS cited count |
| Wuhan University | ✓ | ✓ | ✓ | – | ✓ | ✓ | Publication date; ascending/descending |
| Fuzhou University | ✓ | ✓ | ✓ | ✓ | ✓ | ✓ | Title; year; cited counts from WoS, Scopus, CNKI, Wanfang, and CQVIP; impact factor; ascending/descending |
| **United States** | | | | | | | |
| UC Berkeley | – | – | – | – | – | ✓ | Relevance; title; author; publication date |
| University of Michigan, Ann Arbor | – | – | – | – | – | ✓ | Relevance; title; publication date; deposit date |
| University of Texas at Austin | ✓ | ✓ | – | ✓ | – | ✓ | Relevance; title; date issued; accession date |
| University of Nebraska–Lincoln | ✓ | ✓ | ✓ | – | – | ✓ | Relevance; publication date |
| University of North Carolina at Chapel Hill | ✓ | ✓ | ✓ | ✓ | ✓ | ✓ | Relevance; title; publication date; upload date; and modification date, with ascending/descending options |

Table IV. Item-level Discovery and Access Functions

| Institution | Repository-generated Related Items | External Similar-item Links | Author Aggregation | Scholar Database/ Profile | External Scholarly Links | Locally Hosted Full-text Support | External Full-text/ Source Link |
|---|---|---|---|---|---|---|---|
| **China** | | | | | | | |
| Chongqing University | – | – | ✓ | ✓ | ✓ | – | ✓ |
| Southern University of Science and Technology | – | ✓ | ✓ | ✓ | ✓ | – | ✓ |
| Shanghai Jiao Tong University | ✓ | ✓ | ✓ | ✓ | ✓ | – | ✓ |
| Wuhan University | ✓ | – | ✓ | ✓ | – | – | ✓ |
| Fuzhou University | ✓ | – | ✓ | ✓ | ✓ | – | ✓ |
| **United States** | | | | | | | |
| UC Berkeley | ✓ | – | ✓ | – | – | ✓ | ✓ |

| Institution | Repository-generated Related Items | External Similar-item Links | Author Aggregation | Scholar Database/ Profile | External Scholarly Links | Locally Hosted Full-text Support | External Full-text/ Source Link |
| --- | --- | --- | --- | --- | --- | --- | --- |
| University of Michigan, Ann Arbor | – | – | ✓ | – | – | ✓ | ✓ |
| University of Texas at Austin | – | – | – | – | – | ✓ | – |
| University of Nebraska–Lincoln | – | – | ✓ | – | – | ✓ | – |
| University of North Carolina at Chapel Hill | – | – | ✓ | – | – | ✓ | – |

# Discussion

## Cross-case Patterns in the Ten Selected Repositories

The ten selected repository cases showed several cross-case differences in metadata display, faceted navigation, content scope, and access arrangements. First, several selected Chinese IRs demonstrated features consistent with an integrated IR-CRIS model, suggesting a possible direction of development among the repositories examined. For example, both the University of Hong Kong and Queen’s University Belfast have adopted this approach. The boundaries between IR and CRIS platforms have also become increasingly blurred (Castro et al., 2014). The traditional interoperability model based on DC and OAI-PMH cannot meet the complex requirements of the research context (Asserson and Jeffery, 2010). Moreover, according to Zhong and Jiang (2016) the reasons behind the transformation of IRs into CRIS-like systems can be attributed to the management of researcher identities and research entities, as well as the growing need for research evaluation.

CRIS regards publications as the outcomes of the research process, whereas IR views them as academic resources that should be openly shared. In the next generation of IRs, metadata is no longer limited to Dublin Core. IRs are beginning to incorporate CRIS metadata types, with semantic fields gradually aligning with CRIS semantics, such as project and funding information, and researcher profiles.

Second, compared with the selected U.S. repository cases, the Chinese cases included in this study showed a stronger emphasis on research evaluation-related functions. While the U.S. cases tended to prioritize resource discovery, access, and reuse, several Chinese cases highlighted institutional research outputs through evaluation metrics, researcher profiles, and dashboard-style visualizations. One possible interpretation is that these interface priorities reflect differences in institutional functions and wider scholarly environments. The findings show that systems such as SJTU has extensively integrated non-Dublin Core standard fields, including ESI highly cited indicators, JCR journal rankings, and database indexing information. In the U.S. samples, icons emphasizing rankings or honors are rarely seen; instead, the focus is placed on standardized metadata and clean, minimal facets. This observation is consistent with Zhong and Jiang (2016), who found that Chinese IRs tend to provide overwhelming functionalities and numerous links on a single page.

A further difference among the ten cases concerned content scope and visible full-text access. The Chinese repository cases examined in this study mainly include publications that have already undergone peer review and been publicly released, emphasizing high-output results indexed by core citation databases such as Web of Science. Moreover, the display of publications in the five Chinese university IRs usually remains at the metadata level, which explains why they often provide links to commercial databases. The method of obtaining full texts depends on whether users have access privileges.

In terms of full-text accessibility, website audit showed that direct full-text access was more visible in the five selected U.S. cases than in the five selected Chinese cases. For example, UC eScholarship and UMich Deep Blue ensure seamless circulation of scholarly works through prominent download buttons and clearly stated Creative Commons licenses. In addition, Deep Blue’s faceted navigation includes a ’has file’ filter, further enhancing direct access to full texts. MoreoveR, the selected U.S. repositories place greater emphasis on the inclusion of grey literature. According to Marsolek et al. (2018), who surveyed the IRs of 115 North American ARL universities, 95% of these repositories contain at least one type of grey literature.

## Why These Differences Exist

### Journal-index-based evaluation culture

The success and utilization rate of an IR are inextricably linked to the academic reward systems that govern faculty behavior. Prior literature documents differences between Chinese and U.S. research-evaluation environments. These differences provide one possible context for interpreting the interface patterns observed in the ten cases.

The number of papers indexed by the Web of Science is used to evaluate the research performance of Chinese institutions and individual scholars, which directly affects academic promotion, university rankings, and research funding applications (Shao and Shen, 2012). To encourage scholars to publish in journals indexed by the Web of Science, Chinese universities also offer cash incentive rewards (Peng, 2011). According to the findings of Quan et al. (2017), Chinese universities offer cash rewards from USD30 to USD165,000 for papers published in journals indexed by Web of Science. Therefore, this metric-driven research environment also influences the development of IRs. This also explains why the IRs of Chinese universities surveyed are often filled with indicators related to research evaluation in their presentation. As for working papers, student projects, or theses that have not undergone peer review, these outputs are less likely to be prioritized for inclusion. In addition, such an environment also fosters academic utilitarianism. Scholars engage in publishing primarily for tangible rewards, research benefits, and reputation, focusing entirely on international commercial platforms rather than institutional self-archiving (Ren, 2015).

### Copyright disputes

In the United States, copyright limitations and exceptions are primarily governed by the fair use doctrine codified in the Copyright Act. Rather than enumerating specific permitted uses, U.S. law adopts a flexible, case-by-case approach based on four statutory factors, including the purpose of use, the nature of the copyrighted work, the amount used, and the effect on the potential market (17 U.S.C. § 107). The flexibility of fair use may give U.S. repository managers greater discretion when assessing some preservation and access activities. When facing new technologies or emerging scholarly formats, they may have greater scope for case-specific legal assessment, although institutional policies and risk tolerances can still vary. Librarians can assess the risk of copyright infringement based on specific circumstances. If the risk is manageable, they may proceed with digitization, preservation, and scholarly use.

Chinese copyright law does not contain a general and flexible counterpart to the ’fair use’ doctrine. In contrast, according to Article 24 of the Chinese Copyright Law, the system relies on a ’closed list’ that enumerates specific and clearly defined circumstances under which copyrighted works may be used without permission or payment. Chinese repositories face a stricter and more conservative legal environment. If digital archiving activities are not explicitly listed in China’s closed list, they are presumed to constitute infringement under the law. This forces Chinese IRs to rely more heavily on clearly defined state regulations or already published works, rather than third-party copyrighted materials. This is also one of the reasons why Chinese IRs rarely include grey literature. Even in the few cases where universities such as Xiamen University do collect grey literature, access is restricted to their own faculty and students. This method resolves the disputes arising from copyright issues. However, grey literature plays an irreplaceable role in the generation and evolution of scientific knowledge, with advantages such as rapid dissemination, large data volume, and the ability to supplement and refine previous research (Seymour, 2010). According to a survey on document usage in the Ohio State University institutional repository, theses were the second most frequently accessed type of material, encompassing both graduate and undergraduate works (Connell, 2011).

## Policy environment

Due to concerns about geopolitics, national security, and the strategic control of scientific knowledge (Colglazier, 2023; Lattu, 2023), the Chinese government remains cautious about fully embracing OA. In China, repositories are not primarily instruments for challenging commercial publishing structures, but rather components of the research system’s infrastructure (Montgomery and Ren, 2018). A clear example is that most IRs in Chinese universities are not open to the public and only allow on-campus access, which evidently runs counter to the original purpose of establishing IRs. The Chinese OA environment appears to place stronger emphasis on research management, institutional visibility, and national research capacity than on repository-based public access alone. Chinese higher education institutions are deeply embedded in a political system where ideological and structural consistency are of paramount importance. To achieve state recognition, universities often carry out governance reforms that echo official rhetoric, even when lacking complete institutional readiness (Zhang et al., 2025).

In the United States and Europe, IRs are mainly supported by university libraries, with limited involvement from IT departments and academic faculties (Buehler, 2013, p. 189). In contrast, China has taken a top-down approach, integrating institutional repository development into broader national science and technology strategies aimed at elevating the country to a position of global academic leadership. China’s repositories did not emerge primarily through faculty-led campus authorization movements, but rather through a combination of elite institutional pilot projects and system-level coordination of public research. In the United States, IRs have become part of the academic communication and compliance infrastructure over the past two decades. In China, however, repositories often remain strategic projects or library initiatives, and have not been consistently institutionalized across universities as national norms. This top-down philosophy naturally leads to low levels of participation among faculty and students, which in turn further hinders the development of IRs.

## Implication

First, metadata quality should be regarded as a core component of repository usability. Complete and consistent metadata should include author information, affiliation, publication date, abstract, persistent identifiers, and full-text availability. These basic bibliographic metadata elements can improve the accuracy of search results. We also need to expand the metadata framework. Future theories of knowledge organization should accommodate research evaluation indicators such as ESI and JCR, as well as relational semantics, including scholar profiles and external knowledge graphs.

Second, the concept of IRs should be reshaped. IRs are increasingly merging with CRIS systems, which challenges the traditional definition of IRs built on the Dublin Core framework. However, in the process of integrating IRs with CRIS systems, a more complex design is not necessarily better. From a user experience perspective, a clear navigation structure and well-designed faceted filters can help reduce users’ cognitive load.

Finally, the comparison between Chinese and U.S. institutional repositories indicates that the development of IRs is more likely to be influenced by national contexts. Policy frameworks, research evaluation systems, and copyright environments all influence how repositories are designed and used. Although the U.S. holds a leading position in IR development worldwide, this model should not be regarded as a universal template. Importantly, the selected Chinese cases suggest opportunities to make access status and reuse conditions more visible, where legally and institutionally feasible.

## Conclusion

This study compared ten purposively selected, publicly accessible repository cases in China and the United States, focusing on metadata coverage, faceted navigation, and search and discovery capabilities. The research results show that the selected U.S. IRs tend to emphasize standardized metadata and the availability of full texts. In contrast, the selected Chinese IRs tend to display research-evaluated metadata and adopt more complex faceted structures. These differences suggest that the construction of IRs is influenced not only by technical standards such as Dublin Core and OAI-PMH, but also by academic reward systems, copyright practices, and policy environments.

This study has several limitations. First, the sample size was restricted to ten repositories. Several potentially relevant Chinese universities, such as Peking University and Xiamen University, could not be included because their repositories were not publicly accessible during the data collection process. However, because the number of publicly accessible IRs in China is very limited, it was not possible to further expand the sample. Second, this study mainly relied on visible website features rather than API-based metadata collection or large-scale quantitative analysis. Third, the analysis did not include a detailed comparison of institutional open-access policy.

# Coding Details

*Table V. Core Bibliographic Fields*

| Institution | Title | Author | Publication Date | Journal Title | ISSN/EISSN | Volume/Issue/Pages | Publisher |
|---|---|---|---|---|---|---|---|
| **China** | | | | | | | |
| Chongqing University | ✓ | ✓ | ✓ | ✓ | – | ✓ | – |
| Southern University of Science and Technology | ✓ | ✓ | ✓ | ✓ | ✓ | ✓ | ✓ |
| Shanghai Jiao Tong University | ✓ | ✓ | ✓ | ✓ | ✓ | ✓ | ✓ |
| Wuhan University | ✓ | ✓ | ✓ | ✓ | ✓ | ✓ | – |
| Fuzhou University | ✓ | ✓ | ✓ | ✓ | ✓ | ✓ | – |
| **United States** | | | | | | | |
| UC Berkeley | ✓ | ✓ | ✓ | ✓ | ✓ | ✓ | – |
| University of Michigan, Ann Arbor | ✓ | ✓ | ✓ | ✓ | ✓ | ✓ | ✓ |
| University of Texas at Austin | ✓ | ✓ | ✓ | ✓ | ✓ | – | ✓ |
| University of Nebraska–Lincoln | ✓ | ✓ | ✓ | ✓ | ✓ | ✓ | – |
| University of North Carolina at Chapel Hill | ✓ | ✓ | ✓ | ✓ | ✓ | ✓ | ✓ |

*Table VI. Descriptive and Classification Fields*

| Institution | Abstract | Keywords | Subject Category | Resource Type | Funding Source | Grant or Project Identifier |
|---|---|---|---|---|---|---|
| **China** | | | | | | |
| Chongqing University | ✓ | ✓ | ✓ | ✓ | ✓ | ✓ |
| Southern University of Science and Technology | ✓ | ✓ | ✓ | ✓ | ✓ | ✓ |
| Shanghai Jiao Tong University | ✓ | ✓ | ✓ | ✓ | ✓ | ✓ |
| Wuhan University | ✓ | ✓ | – | ✓ | ✓ | ✓ |
| Fuzhou University | ✓ | ✓ | ✓ | ✓ | – | – |
| **United States** | | | | | | |
| UC Berkeley | ✓ | – | – | – | – | – |
| University of Michigan, Ann Arbor | ✓ | ✓ | ✓ | ✓ | – | – |
| University of Texas at Austin | ✓ | ✓ | – | ✓ | – | – |
| University of Nebraska–Lincoln | ✓ | – | ✓ | ✓ | – | – |
| University of North Carolina at Chapel Hill | ✓ | ✓ | – | ✓ | ✓ | ✓ |

*Table VII. Research Evaluation and Usage Indicators*

| Institution | Citation Count | ESI Highly Cited Paper | ESI Hot Paper | JCR Quartile/Rank | Download Count |
| --- | --- | --- | --- | --- | --- |
| **China** | | | | | |
| Chongqing University | ✓ | – | – | – | – |
| Southern University of Science and Technology | ✓ | – | – | ✓ | – |
| Shanghai Jiao Tong University | ✓ | – | – | – | – |
| Wuhan University | ✓ | – | – | – | – |
| Fuzhou University | ✓ | ✓ | ✓ | ✓ | – |
| **United States** | | | | | |
| UC Berkeley | ✓ | – | – | – | ✓ |
| University of Michigan, Ann Arbor | ✓ | – | – | – | – |
| University of Texas at Austin | – | – | – | – | – |
| University of Nebraska–Lincoln | ✓ | – | – | – | ✓ |
| University of North Carolina at Chapel Hill | – | – | – | – | – |

*Table VIII. Persistent Identifiers (PIDs) and Links*

| Institution | DOI | Handle / Permanent URL | WoS UID | Scopus ID | PubMed ID | External Database Record Link |
| --- | --- | --- | --- | --- | --- | --- |
| **China** | | | | | | |
| Chongqing University | ✓ | – | – | – | – | ✓ |
| Southern University of Science and Technology | ✓ | ✓ | ✓ | – | – | ✓ |
| Shanghai Jiao Tong University | ✓ | – | ✓ | ✓ | ✓ | ✓ |
| Wuhan University | ✓ | ✓ | – | – | – | ✓ |
| Fuzhou University | ✓ | – | ✓ | – | – | ✓ |
| **United States** | | | | | | |
| UC Berkeley | ✓ | ✓ | – | – | ✓ | – |
| University of Michigan, Ann Arbor | ✓ | ✓ | – | – | – | – |
| University of Texas at Austin | ✓ | ✓ | – | – | – | – |
| University of Nebraska–Lincoln | – | – | – | – | – | – |
| University of North Carolina at Chapel Hill | ✓ | – | – | – | – | – |